%% file: Optimal_and_Suboptimal_Scheduling_of_the_Dual_Resource_Job_Shop_Problem_with_Multi-Skilled_Workforce_MISTA_2027.tex
\documentclass{svjour3}                     
\smartqed  
\usepackage{hyperref}
\usepackage{graphicx}
\usepackage{xcolor}
\usepackage{booktabs}
\usepackage{amsmath}
\usepackage{algorithm}

\usepackage{algpseudocode}
\usepackage{tcolorbox}

\usepackage{tabularx}
\usepackage{makecell}
\usepackage{pdflscape}
\usepackage{caption}
\usepackage{subcaption}
\usepackage{multirow}
\usepackage{amssymb}
\usepackage{comment}

\hypersetup{hidelinks}

\journalname{MISTA 2027}

\begin{document}

\title{Optimal and Suboptimal Scheduling of the Dual Resource Job Shop Problem with Multi-Skilled Workforce}

\author{Robin Persson \and Jacob Andreasson \and Sabino Francesco Roselli}

\institute{Department of Electrical Engineering, Chalmers University of Technology, \\ Gothenburg, Sweden \\
\email{rhm.persson@gmail.com, jacobandreasson00@gmail.com, rsabino@chalmers.se}}

\maketitle

\begin{abstract}
The dual-resource flexible job shop problem (DR-FJSP) presented in this work derives from a real-world production system, where each operation needs a machine, a qualified worker or both, including sequence-dependent setup and cleaning times. We propose a MILP (Gurobi), an SMT (Z3) and a CP (OR-Tools CP-SAT) formulation of the problem and compare them with a seeded genetic algorithm (GA) and with a greedy dispatching heuristic representative of current practice. We benchmark the different methods on 100 synthetic instances and 21 real-world instances, and find that, of the exact methods, CP-SAT is by far the strongest; as expected, GA offers greater scalability at the cost of solution quality, but interestingly, the ranking depends on the due-date structure rather than on instance size: with end-of-day due dates the GA gives the lowest total tardiness and CP-SAT rarely terminates, whereas with due dates spread over the day CP-SAT proves optimality on 19 instances. Moreover, a parameter study shows that the GA is driven mainly by mutation around its heuristic seeds.
\end{abstract}

\section{Introduction}
\label{intro}
\input{version3/text_body/introduction_short}

\section{Problem, Model and Methods}
\label{prel}
\subsection{Problem Description}
\input{version3/text_body/preliminaries_short}

\subsection{Model Formulation}
\label{meth}
\input{version3/text_body/model_short}

\subsection{Approximate Methods}
\input{version3/text_body/methods_short}

\section{Experiments, Results and Discussion}
\label{res}
\input{version3/text_body/experiments_short}
\input{version3/text_body/results_short}

\section{Conclusions}
\label{concl}
\input{version3/text_body/conclusions_short}

\bibliographystyle{plain}
\bibliography{version2/references_Roselli}

\end{document}

%% file: version3/text_body/introduction_short.tex
In many assembly and test environments, machines are not the only scarce resource: an operation can start only when a suitable workstation and a qualified worker are available at the same time. Such \emph{dual-resource constrained} systems have been studied since the 1980s~\cite{treleven1989,gargeya1996}, and their flexible job shop variant (DR-FJSP) receives growing attention as shop floors rely on cross-trained workforces~\cite{FelanFry2001,dauzere2024}. The DR-FJSP is NP-hard, since it generalizes the job shop problem. Its relevance grows as schedules are recomputed frequently from enterprise data~\cite{industry4.0_FJSP} and machines, workers and maintenance are scheduled jointly~\cite{geurtsen2023}.

Early work on dual-resource constrained systems was simulation-based and focused on labour assignment and dispatching rules~\cite{treleven1989,gargeya1996,FelanFry2001}. For the DR-FJSP, which adds worker assignment to the flexible job shop~\cite{chaudhry2016,dauzere2024}, most solution methods are metaheuristics, such as variable neighbourhood search~\cite{lei2014}, a fruit fly algorithm~\cite{zheng2016}, a memetic algorithm~\cite{gong2018}, and genetic algorithms with learning effects~\cite{wu} or setup times~\cite{teng}. Closest to our setting are Andrade-Pineda et al.~\cite{andrade2020}, who study a DR-FJSP for a repair shop with worker-dependent eligibility, and Kress et al.~\cite{kress2019}, who consider a worker-constrained FJSP with sequence-dependent setups on random and real instances; both develop dedicated heuristics or decompositions. Further DR-FJSP variants consider loading and unloading operations~\cite{wu2021}, differences in worker proficiency~\cite{wang}, and, closest to our setup and cleaning times, sequence-dependent setups combined with operator skills in the textile industry~\cite{perroux2024fjsp}. These studies mostly compare metaheuristics with each other, rarely with exact solvers under the same time budget.

On the exact side, disjunctive constraints give weak relaxations in big-M MILP models, which makes constraint programming attractive: Naderi et al.~\cite{naderi2023} find CP better than MIP on most of twelve shop scheduling problems, and CP has been applied to the FJSP with worker flexibility~\cite{meng2021} and with multiple resources~\cite{kasapidis2025}. OR-Tools CP-SAT~\cite{ortools,perron2023cpsatlp} is open source and competitive with commercial CP solvers~\cite{lan2025pyjobshop}, and SMT solvers, together with their optimization extension~\cite{monniaux2016smt,sebastiani2017optimization}, were found competitive with respect to MILP on the job shop problem~\cite{sabino}. On the other hand, dispatching rules remain the industrial default~\cite{pinedo}, due to their simplicity, though not necessarily their optimality. To our knowledge, MILP, SMT, CP, a GA and the dispatching rules in use have not been compared on the same DR-FJSP with setup and cleaning times, nor has the effect of real data structure on their ranking been studied.

We address this gap and validate the methods on real data from Thorlabs Sweden AB, a manufacturer of photonic tools whose mostly manual production is organised in pools of work and test benches. Our contributions are:
\begin{itemize}
    \item MILP (Gurobi), SMT (Z3) and CP (OR-Tools CP-SAT) formulations of a DR-FJSP with operation types, worker qualifications, and setup and cleaning times, alongside a seeded GA and a greedy heuristic;
    \item a comparison of such methods over 100 synthetic instances and 21 real-world production instances under two due-date regimes;
    \item a computational analysis showing that the data structure, rather than instance size, determines the best method, and that the GA is driven mainly by mutation around its seeds.
\end{itemize}
Section~\ref{prel} presents the problem, the model and the methods, Section~\ref{res} reports and discusses the experiments, and Section~\ref{concl} concludes.

%% file: version3/text_body/preliminaries_short.tex
Production at Thorlabs is organised in cells containing \emph{pools} of work- and test-benches, each dedicated to a product category. Pools locally resemble (hybrid) flow shops, but some routes use machines shared across pools.

Let $J$ be the set of jobs. Job $j\in J$ follows a fixed route, the ordered set of operations $O_j$, belongs to pool $pool(j)$ and has due date $d_j$; $O=\{(j,i)\mid j\in J,\,i\in O_j\}$ is the set of all operations. Operation $(j,i)$ has a type $\tau(j,i)\in\{M,W,BW\}$: it needs a machine only, a worker only, or both at once. We write $O^M$, $O^W$ and $O^{BW}$ for the operations of each type. It can be processed on the machines $M_{ji}\subseteq M$, taking $p^M_{jim}$ on machine $m$, and by the workers $W_j\subseteq W$ qualified for job $j$, taking $p^W_{jiw}$ with worker $w$; an operation of type $BW$ occupies both resources for $\max(p^M_{jim},p^W_{jiw})$. A machine changeover time $s^M$ is incurred between consecutive operations of a job on different machines, a setup time $s^W$ when a worker switches job, and a cleaning time $c$ when a worker moves to a job in another pool. $G$ is an upper bound on the schedule horizon, e.g.\ the sum of all processing times.

%% file: version3/text_body/model_short.tex
The decision variables are the start and completion times $t_{ji},T_{ji}\in[0,G]$ of each operation, the binary assignments $y_{jim}$ (operation $(j,i)$ on machine $m$) and $z_{jiw}$ (operation $(j,i)$ by worker $w$), and the makespan $C_{max}$. With $m_{ji}$ the machine assigned to $(j,i)$ and $\delta_{j_1j_2}=s^W[j_1\neq j_2]+c\,[pool(j_1)\neq pool(j_2)]$, where $[\cdot]$ is 1 if the condition holds and 0 otherwise, the model reads:
{\small
\begin{align}
& \min\; C_{max} \quad\text{or}\quad \min\textstyle\sum_{j\in J}\max\{0,\,T_{j,|O_j|}-d_j\} && \label{obj}\\
& \textstyle\sum_{m\in M_{ji}}y_{jim}=1,\; \sum_{w\in W_j}z_{jiw}=0 && \forall (j,i)\in O^{M} \label{assigM}\\
& \textstyle\sum_{m\in M_{ji}}y_{jim}=0,\; \sum_{w\in W_j}z_{jiw}=1 && \forall (j,i)\in O^{W} \label{assigW}\\
& \textstyle\sum_{m\in M_{ji}}y_{jim}=1,\; \sum_{w\in W_j}z_{jiw}=1 && \forall (j,i)\in O^{BW} \label{assigBW}\\
& y_{jim}\Rightarrow T_{ji}=t_{ji}+p_{jim}^M && \forall (j,i)\in O^{M} \label{compM}\\
& z_{jiw}\Rightarrow T_{ji}=t_{ji}+p_{jiw}^W && \forall (j,i)\in O^{W} \label{compW}\\
& (y_{jim}\land z_{jiw})\Rightarrow T_{ji}=t_{ji}+\max(p_{jiw}^W,p_{jim}^M) && \forall (j,i)\in O^{BW} \label{compBW}\\
& t_{j,i+1}\geq T_{ji}+s^M[m_{ji}\neq m_{j,i+1}] && \forall j,\ i<|O_j| \label{prec}\\
& y_{j_1 i_1 m}\land y_{j_2 i_2 m}\Rightarrow (t_{j_2 i_2}\geq T_{j_1 i_1})\vee(t_{j_1 i_1}\geq T_{j_2 i_2}) && \forall m \label{noM}\\
& z_{j_1 i_1 w}\land z_{j_2 i_2 w}\Rightarrow (t_{j_2 i_2}\geq T_{j_1 i_1}+\delta_{j_1j_2})\vee(t_{j_1 i_1}\geq T_{j_2 i_2}+\delta_{j_1j_2}) && \forall w \label{noW}\\
& C_{max}\geq T_{ji} && \forall (j,i)\in O \label{cmax}
\end{align}}
The objective~\eqref{obj} is the makespan in the benchmark experiments and the total tardiness in the production experiments. Constraints~\eqref{assigM}--\eqref{assigBW} assign one machine, one worker or one of each according to the operation type, and~\eqref{compM}--\eqref{compBW} set the completion times. Constraint~\eqref{prec} enforces the route, with a changeover when consecutive operations change machine. Constraints~\eqref{noM} and~\eqref{noW} hold for every pair of distinct operations $(j_1,i_1)\neq(j_2,i_2)$ and prevent overlaps on a machine and on a worker, the latter with the setup and cleaning gap $\delta_{j_1j_2}$; \eqref{cmax} defines the makespan. Z3 takes the model as stated. In the MILP, completion times are linear in the assignments and each disjunction is linearised with an ordering binary and big-M terms based on $G$. In CP-SAT, each operation has optional interval variables per eligible machine, so that~\eqref{noM} becomes one global \textsc{NoOverlap} constraint per machine, while~\eqref{noW} is kept as pairwise disjunctions.

%% file: version3/text_body/methods_short.tex
\paragraph{Greedy heuristic:} Jobs are sorted by a priority rule (EDD, SPT, LPT, or the start dates of the ERP system), and workers by increasing flexibility, so that versatile workers are kept for jobs with few alternatives. Jobs are then scheduled forward one at a time: each job takes the earliest available qualified worker, each of its operations the earliest available eligible machine, and setup and cleaning times are added from the worker's previous operation.

\paragraph{Genetic algorithm:} The GA follows~\cite{wu} without its neighbourhood search, and is implemented in pymoo~\cite{pymoo}. An individual consists of three chromosomes with one gene per operation: an operation sequence (the $k$-th occurrence of job $j$ denotes its $k$-th operation, so every permutation respects the routes) and the machine and worker assigned to each operation. The decoder scans the sequence and starts each operation as early as its job, machine and worker allow, adding changeover, setup and cleaning times. The population is seeded with the heuristic schedules (EDD, SPT, LPT) and completed with random individuals. Parents are chosen by tournament selection of size $s$; crossover, with probability $c_p$, recombines the sequence by an order-preserving operator and the assignments by multi-point and two-point crossover, repairing infeasible assignments by resampling an eligible resource. Mutation, with probability $p_{mut}$, swaps two sequence genes or resamples one machine or worker gene, with probabilities $p_{osc}$, $p_{mac}$ and $p_{wac}$.

%% file: version3/text_body/experiments_short.tex
\subsection{Experimental design}
\label{sec:design}
\emph{Experiment~I} compares the five methods on 100 synthetic instances with makespan as objective. They range from 3 jobs, 3 machines and 3 workers to 20 jobs, 15 machines and 12 workers, with processing times drawn from $[1,99]$, and form two sets, A and B, that differ mainly in the number of pools, with five instances per configuration. \emph{Experiment~II} compares CP-SAT, the GA and the heuristic on 21 production instances from a two-day window of Thorlabs' ERP system (7 to 68 jobs, 12 to 25 machines, 16 or 17 workers), with total tardiness as objective. First, all jobs are due at the end of their day, at 480 or 960 minutes; Subsequently, due dates are drawn from $[60,960]$. In the ERP data, an operation has the same processing time on all eligible resources.

Every method has a one-hour limit per instance; the GA also stops after 500 generations without improvement and is run five times per instance. The exact solvers start without an initial solution. The heuristic uses LPT on the benchmarks and EDD on the production instances. We used an Intel Core Ultra 7 155H with 32\,GB RAM, Gurobi 13.0.1, Z3 4.16 and OR-Tools 9.15, each on a single thread with default settings\footnote{ Detailed result tables, the solver-specific formulations and the full GA parameter study are available at~\url{https://github.com/Chalmers-Control-Automation-Mechatronics/DR-FJSP}}.

\paragraph{GA tuning:} The GA was tuned on six production instances (28 to 48 jobs) with a budget of 10\,000 evaluations and total lateness as objective, giving $N=10$, $c_p=0.2$, $s=4$, $p_{mut}=0.8$ and $p_{osc}=p_{mac}=p_{wac}=0.2$. Small populations ($5\le N\le 25$) and low crossover probabilities ($c_p\le 0.4$) worked best, far from the values of~\cite{wu}, and runs without machine and worker crossover converged faster, because these operators trigger many repairs that discard inherited assignments. An ANOVA shows that, among the parameters, only population size and the assignment crossover are significant on all instances.

%% file: version3/text_body/results_short.tex
\begin{figure}[t]
    \centering
    \includegraphics[width=0.56\textwidth]{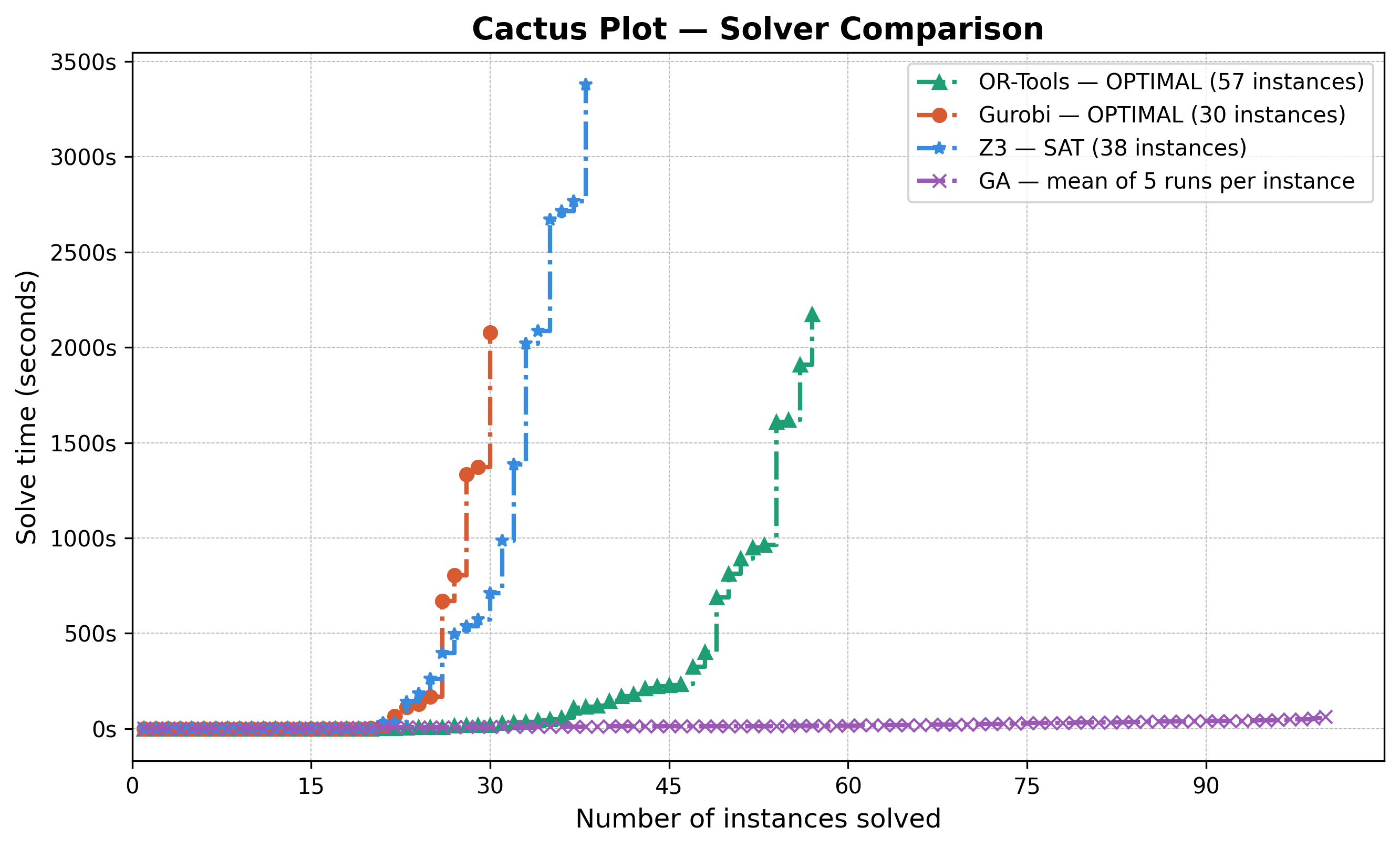}
    \caption{Instances solved to proven optimality over time for the exact solvers; for the GA, all instances (mean of five runs).}
    \label{fig:cactus}
\end{figure}

\subsection{Experiment I: Synthetic Benchmarks}
\begin{figure}[t]
    \centering
    \begin{subfigure}[b]{1\textwidth}
    \centering
    \includegraphics[width=\linewidth]{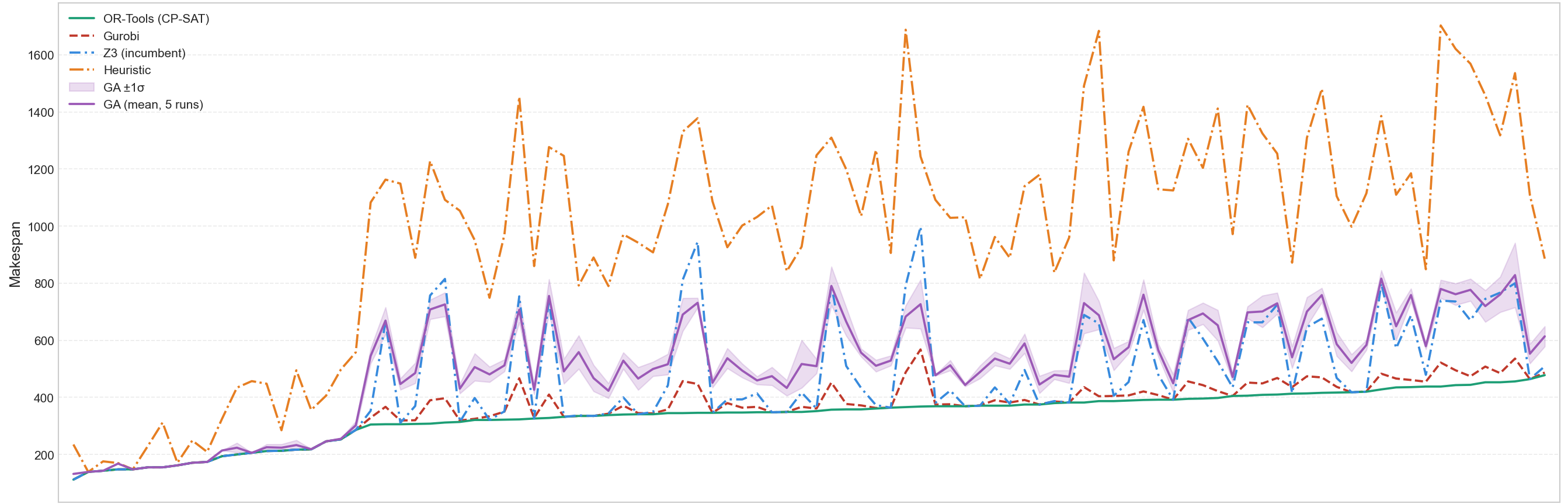}
    \caption{Makespan, instances sorted by OR-Tools makespan.}
    \end{subfigure}
    \par\smallskip
    \begin{subfigure}[b]{\textwidth}
    \centering
    \includegraphics[width=\linewidth]{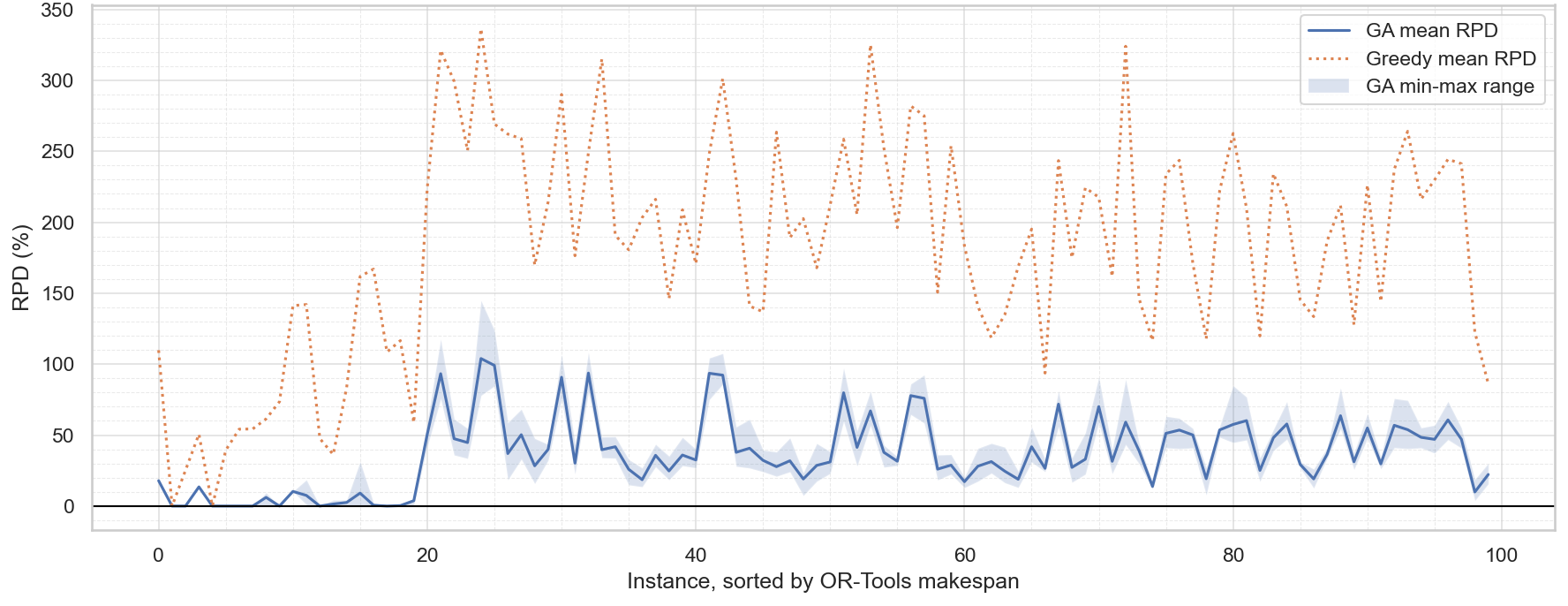}
    \caption{Relative percentage difference to OR-Tools.}
    \end{subfigure}
    \caption{Solution quality of the GA and the heuristic compared with the best OR-Tools solution.}
    \label{fig:quality}
\end{figure}

Within the hour, CP-SAT proves optimality on 57 of the 100 instances, Z3 on 38 and Gurobi on 30 (Fig.~\ref{fig:cactus}). Gurobi and Z3 degrade sharply beyond $7\times4\times3$, while CP-SAT still solves two of the five largest instances in each set. We attribute this mainly to its global no-overlap constraint, whose propagation prunes infeasible orderings early, whereas big-M constraints give the MILP weak relaxations and Z3 lacks comparable propagation. Z3 proves optimality more often than Gurobi, but Gurobi returns equal or better incumbents when neither terminates (Fig.~\ref{fig:quality}).

\begin{figure}[b]
    \centering
    \includegraphics[width=0.74\textwidth]{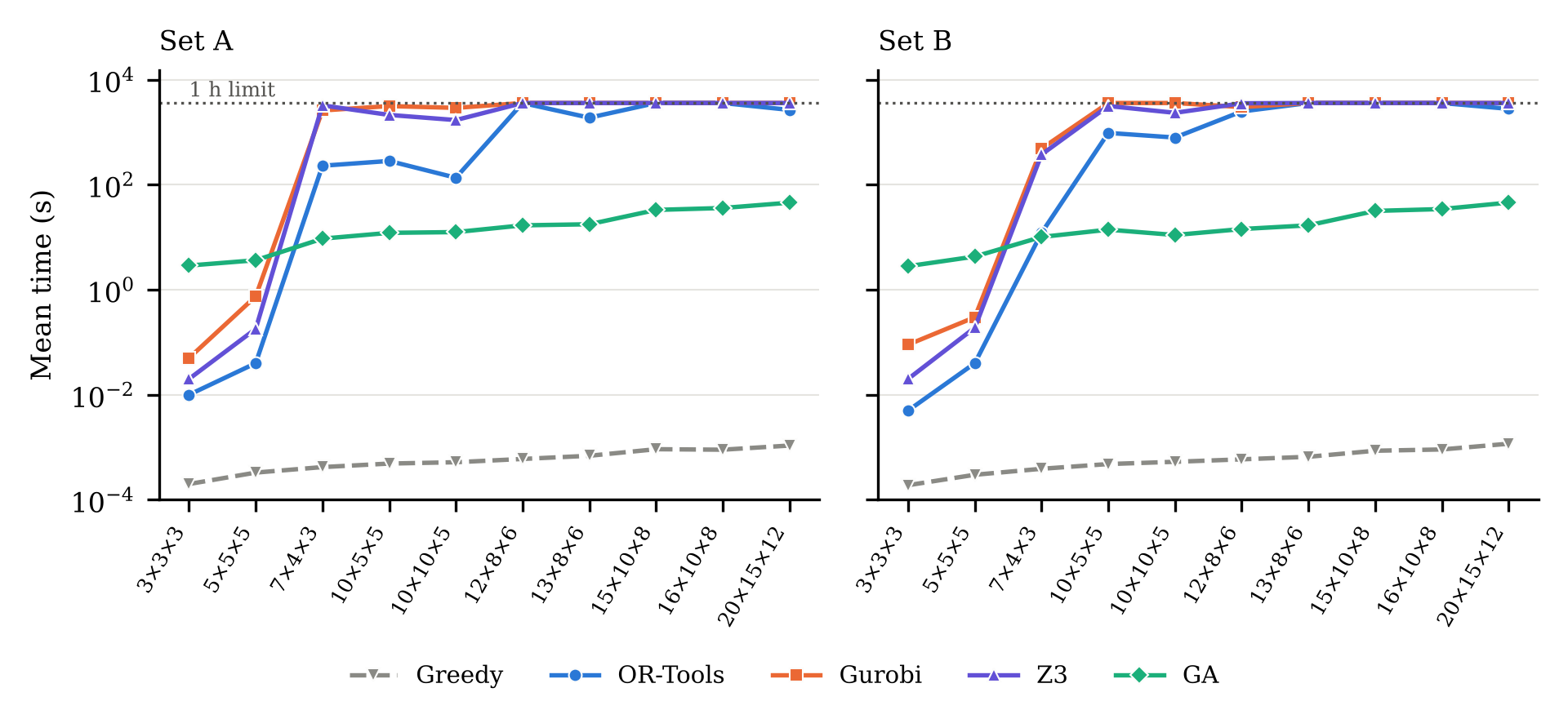}
    \caption{Mean runtime per configuration (jobs$\times$machines$\times$workers) in sets A and B, over all five instances, with timeouts counted as 3600\,s.}
\label{fig:runtime}
\end{figure}

The runtimes of the exact methods grow from fractions of a second to thousands of seconds, while the GA needs between 3 and 46 seconds and the heuristic about a millisecond (Fig.~\ref{fig:runtime}). The GA is close to optimal on the smallest instances, but typically 20--80\% above the best CP-SAT solution on larger ones; the heuristic is usually 100\% or more above (Fig.~\ref{fig:quality}). The gap is consistent with the tuning results: since the assignment crossover destroys inherited structure, the GA behaves largely as a mutation-driven local search around its seeds. Randomly generated instances lack the bottlenecks of real production, however, so the ranking need not carry over to industrial data.

\subsection{Experiment II: Production Instances}
\begin{figure}[h]
    \centering
    \includegraphics[width=\textwidth]{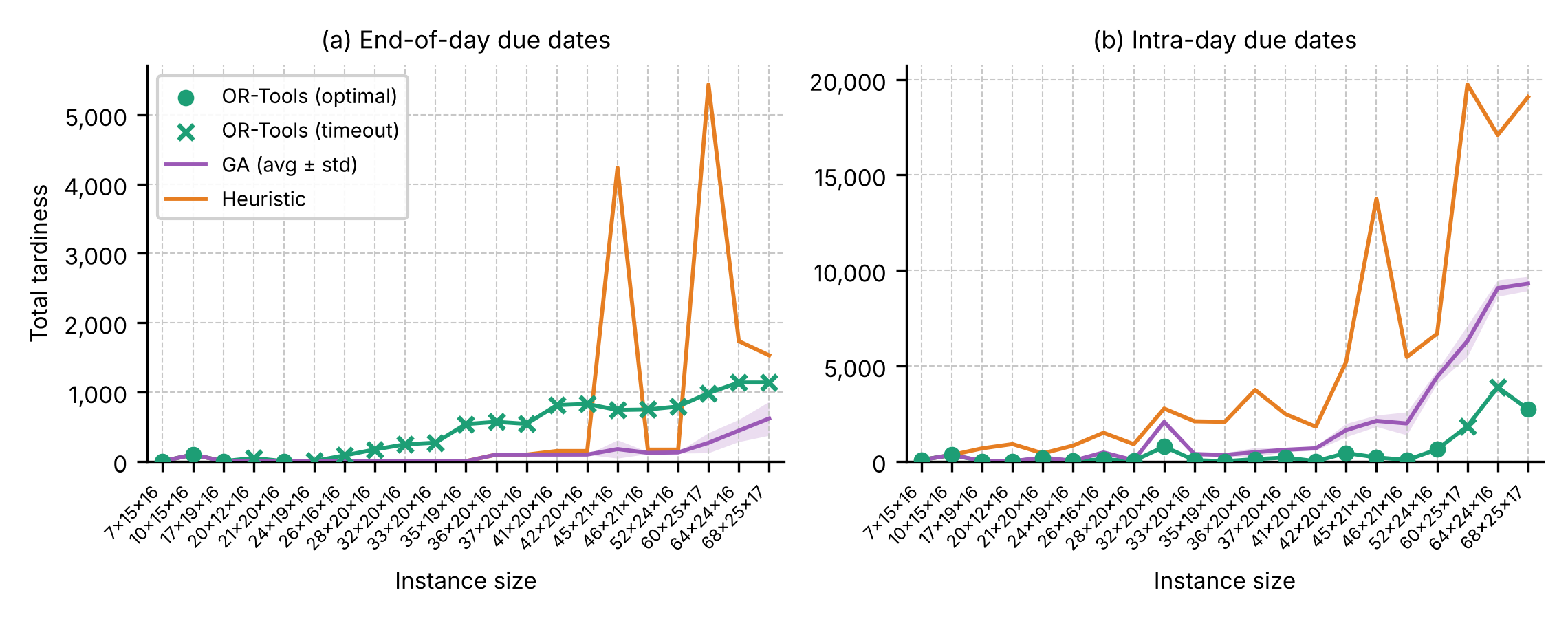}
    \caption{Total tardiness on the 21 production instances with (a) end-of-day and (b) intra-day due dates. The shaded area is $\pm$ one standard deviation of the GA.}
    \label{fig:tardiness}
\end{figure}

\paragraph{End-of-day due dates:}On production data the ranking is reversed (Fig.~\ref{fig:tardiness}a). The GA and the heuristic obtain the same tardiness up to 37 jobs, mostly zero, after which the heuristic falls behind. CP-SAT proves optimality on only 4 of the 21 instances; where it times out, its tardiness is higher than that of the GA on every instance and than that of the heuristic on most. The data explain this: processing times are identical across the eligible resources, which makes assignment decisions nearly irrelevant, and many jobs share one of the two due dates, so the problem reduces largely to sequencing with many solutions of equal cost. A greedy rule does well when most choices are interchangeable, the GA is well suited to sequencing, and CP-SAT finds little to propagate on and exhausts its time limit.

\paragraph{Intra-day due dates:} With due dates spread over the day, CP-SAT proves optimality on 19 of the 21 instances, failing only on those with 60 and 64 jobs (Fig.~\ref{fig:tardiness}b). The 68-job instance, which timed out in the previous experiment, is solved in about 3300 seconds, which confirms that structure rather than size caused the earlier timeouts. The heuristic loses its advantage, reaching several times the tardiness of the other methods on the largest instances. The GA still improves on it, but its gap to the optimum widens with size (9305 against 2718 on the 68-job instance) and its runtime grows to about 600 seconds; the GA stops in local optima that CP-SAT proves to be suboptimal.
Practical implications. Beyond daily scheduling, the model can evaluate cross-training scenarios and reveal dependence on a few specialised workers.

%% file: version3/text_body/conclusions_short.tex
In this work we modelled a multi-skilled production environment as a DR-FJSP with setup and cleaning times and compared MILP, SMT and CP formulations with a seeded GA and a dispatching heuristic. CP-SAT proved to be the strongest exact method on synthetic instances, and the GA the fastest way to good solutions. On production data, the ranking depends on the due-date structure: the GA is best when many jobs share a due date, CP-SAT when due dates are spread out. The most relevant extension is worker-dependent processing times: in our production data, identical processing times across eligible resources made assignment nearly irrelevant, whereas differences in worker proficiency would make it a real decision and may change the ranking of the methods. Future work will also add queue times and availability calendars, study rescheduling, and replace the repair-based crossover with feasibility-preserving operators.

%% file: version2/references_Roselli.bib
@book{pinedo,
  author    = {Pinedo, Michael L.},
  title     = {Scheduling: Theory, Algorithms, and {Systems}},
  publisher = {Springer International Publishing},
  address   = {Cham},
  year      = {2022},
  doi       = {10.1007/978-3-031-05921-6}
}

@article{geurtsen2023,
  author  = {Geurtsen, M.},
  title   = {Production, Maintenance and Resource Scheduling: A Review},
  journal = {European Journal of Operational Research},
  volume  = {305},
  pages   = {501--529},
  year    = {2023}
}

@article{FelanFry2001,
  author  = {Felan, J. T. and Fry, T. D.},
  title   = {Multi-Level Heterogeneous Worker Flexibility in a Dual Resource Constrained (DRC) Job Shop},
  journal = {International Journal of Production Research},
  volume  = {39},
  number  = {14},
  pages   = {3041--3059},
  year    = {2001}
}

@article{teng,
  author  = {Teng, G.},
  title   = {An Improved Genetic Algorithm for Dual-Resource Constrained Flexible Job Shop Scheduling Problem with Tool-Switching Dependent Setup Time},
  journal = {Expert Systems with Applications},
  volume  = {281},
  pages   = {127496},
  year    = {2025},
  doi     = {10.1016/j.eswa.2025.127496}
}

@article{wang,
    author = {C. Wang and D. Fan and Y. Liu and S. Ren and J. Wang},
    title ={Dual-resource flexible job shop scheduling considering worker proficiency differences},
    journal = {Computers \& Operations Research, vol. 184, p. 107216},
    year = { Dec. 2025}
   
}

@inproceedings{perroux2024fjsp,
  author    = {Tom Perroux and Taha Arbaoui and Leila Merghem-Boulahia},
  title     = {The Flexible Job Shop Scheduling Problem with Setups and Operator Skills: An Application in the Textile Industry},
  booktitle = {Proceedings of the 18th IFAC Symposium on Information Control Problems in Manufacturing (INCOM 2024)},
  year      = {2024},
  pages     = {1090--1095},
  address   = {Vienna, Austria},
  doi       = {10.1016/j.ifacol.2024.09.125},
  note      = {HAL Id: hal-04811448}
}

@article{wu,
author = {Wu, Rui and Li, Yibing and Guo, Shunsheng and Wenxiang, Xu},
year = {2018},
month = {10},
pages = {},
title = {Solving the dual-resource constrained flexible job shop scheduling problem with learning effect by a hybrid genetic algorithm},
volume = {10},
journal = {Advances in Mechanical Engineering},
doi = {10.1177/1687814018804096}
}

@ARTICLE{pymoo,
    author={J. {Blank} and K. {Deb}},
    journal={IEEE Access},
    title={pymoo: Multi-Objective Optimization in Python},
    year={2020},
    volume={8},
    number={},
    pages={89497-89509},
}

@article{monniaux2016smt,
  author    = {David Monniaux},
  title     = {A Survey of Satisfiability Modulo Theory},
  journal   = {ACM Computing Surveys},
  year      = {2016},
  volume    = {51},
  number    = {1},
  pages     = {1--36},
  doi       = {10.1145/2992789}
}

@INPROCEEDINGS{sabino,
  author={Roselli, Sabino Francesco and Bengtsson, Kristofer and Åkesson, Knut},
  booktitle={2018 IEEE 14th International Conference on Automation Science and Engineering (CASE)}, 
  title={{SMT} Solvers for Job-Shop Scheduling Problems: Models Comparison and Performance Evaluation}, 
  year={2018},
  volume={},
  number={},
  pages={547-552},
  doi={10.1109/COASE.2018.8560344}}

@article{sebastiani2017optimization,
  title={On Optimization Modulo Theories, {MaxSMT} and Sorting Networks},
  author={Sebastiani, Roberto and Trentin, Patrick},
  journal={arXiv preprint arXiv:1702.02385},
  year={2017},
  doi={10.48550/arXiv.1702.02385}
}

@article{industry4.0_FJSP,
author = {Ramadan, Muawia and Salah, Bashir and Othman, Mohammed and Arsath Abbasali, Ayubali},
year = {2020},
month = {03},
pages = {2272},
title = {{Industry 4.0}-Based Real-Time Scheduling and Dispatching in Lean Manufacturing Systems},
volume = {12},
journal = {Sustainability},
doi = {10.3390/su12062272}
}

@article{treleven1989,
  author  = {Treleven, Mark},
  title   = {A Review of the Dual Resource Constrained System Research},
  journal = {IIE Transactions},
  year    = {1989},
  volume  = {21},
  number  = {3},
  doi     = {10.1080/07408178908966233}
}

@article{gargeya1996,
  author  = {Gargeya, Vidyaranya B. and Deane, Richard H.},
  title   = {Scheduling Research in Multiple Resource Constrained Job Shops: A Review and Critique},
  journal = {International Journal of Production Research},
  year    = {1996},
  volume  = {34},
  number  = {8}
}

@article{chaudhry2016,
  author  = {Chaudhry, Imran Ali and Khan, Abdul Aziz},
  title   = {A Research Survey: Review of Flexible Job Shop Scheduling Techniques},
  journal = {International Transactions in Operational Research},
  year    = {2016},
  volume  = {23},
  number  = {3},
  pages   = {551--591}
}

@article{dauzere2024,
  author  = {Dauz{\`e}re-P{\'e}r{\`e}s, St{\'e}phane and Ding, Junwen and Shen, Liji and Tamssaouet, Karim},
  title   = {The Flexible Job Shop Scheduling Problem: A Review},
  journal = {European Journal of Operational Research},
  year    = {2024},
  volume  = {314},
  number  = {2},
  pages   = {409--432},
  doi     = {10.1016/j.ejor.2023.05.017}
}

@article{lei2014,
  author  = {Lei, Deming and Guo, Xiuping},
  title   = {Variable Neighbourhood Search for Dual-Resource Constrained Flexible Job Shop Scheduling},
  journal = {International Journal of Production Research},
  year    = {2014},
  volume  = {52},
  number  = {9},
  pages   = {2519--2529},
  doi     = {10.1080/00207543.2013.849822}
}

@article{zheng2016,
  author  = {Zheng, Xiao-long and Wang, Ling},
  title   = {A Knowledge-Guided Fruit Fly Optimization Algorithm for Dual Resource Constrained Flexible Job-Shop Scheduling Problem},
  journal = {International Journal of Production Research},
  year    = {2016},
  volume  = {54},
  pages   = {5554--5566}
}

@article{gong2018,
  author  = {Gong, Xuran and Deng, Qianwang and Gong, Guiliang and Liu, Wei and Ren, Qinghua},
  title   = {A Memetic Algorithm for Multi-Objective Flexible Job-Shop Problem with Worker Flexibility},
  journal = {International Journal of Production Research},
  year    = {2018},
  volume  = {56},
  number  = {7},
  pages   = {2506--2522}
}

@article{wu2021,
  author  = {Wu, Xiuli and Peng, Junjian and Xiao, Xiao and Wu, Shaomin},
  title   = {An Effective Approach for the Dual-Resource Flexible Job Shop Scheduling Problem Considering Loading and Unloading},
  journal = {Journal of Intelligent Manufacturing},
  year    = {2021},
  volume  = {32},
  pages   = {707--728}
}

@article{andrade2020,
  author  = {Andrade-Pineda, Jose L. and Canca, David and Gonzalez-R, Pedro L. and Calle, M.},
  title   = {Scheduling a Dual-Resource Flexible Job Shop with Makespan and Due Date-Related Criteria},
  journal = {Annals of Operations Research},
  year    = {2020},
  volume  = {291},
  pages   = {5--35},
  doi     = {10.1007/s10479-019-03196-0}
}

@article{kress2019,
  author  = {Kress, Dominik and M{\"u}ller, David and Nossack, Jenny},
  title   = {A Worker Constrained Flexible Job Shop Scheduling Problem with Sequence-Dependent Setup Times},
  journal = {OR Spectrum},
  year    = {2019},
  volume  = {41},
  number  = {1},
  pages   = {179--217},
  doi     = {10.1007/s00291-018-0537-z}
}

@article{naderi2023,
  author  = {Naderi, Bahman and Ruiz, Rub{\'e}n and Roshanaei, Vahid},
  title   = {Mixed-Integer Programming vs. Constraint Programming for Shop Scheduling Problems: New Results and Outlook},
  journal = {INFORMS Journal on Computing},
  year    = {2023},
  volume  = {35},
  number  = {4},
  pages   = {817--843},
  doi     = {10.1287/ijoc.2023.1287}
}

@article{meng2021,
  author  = {Meng, Leilei and Lu, Chao and Zhang, Biao and Ren, Yaping and Lv, Chang and Sang, Hongyan and Li, Junqing and Zhang, Chaoyong},
  title   = {Constraint Programming for Solving Four Complex Flexible Shop Scheduling Problems},
  journal = {IET Collaborative Intelligent Manufacturing},
  year    = {2021},
  doi     = {10.1049/cim2.12005}
}

@article{kasapidis2025,
  author  = {Kasapidis, Gregory A. and Paraskevopoulos, Dimitris C. and Mourtos, Ioannis and Repoussis, Panagiotis P.},
  title   = {A Unified Solution Framework for Flexible Job Shop Scheduling Problems with Multiple Resource Constraints},
  journal = {European Journal of Operational Research},
  year    = {2025},
  volume  = {320},
  number  = {3},
  pages   = {479--495},
  doi     = {10.1016/j.ejor.2024.08.010}
}

@misc{lan2025pyjobshop,
  author        = {Lan, Leon and Berkhout, Joost},
  title         = {{PyJobShop}: Solving Scheduling Problems with Constraint Programming in {Python}},
  year          = {2025},
  eprint        = {2502.13483},
  archivePrefix = {arXiv}
}

@inproceedings{perron2023cpsatlp,
  author    = {Perron, Laurent and Didier, Fr{\'e}d{\'e}ric and Gay, Steven},
  title     = {The {CP-SAT-LP} Solver},
  booktitle = {29th International Conference on Principles and Practice of Constraint Programming (CP 2023)},
  series    = {LIPIcs},
  year      = {2023},
  pages     = {3:1--3:2}
}

@misc{ortools,
  author = {Perron, Laurent and Furnon, Vincent},
  title  = {{OR-Tools}},
  year   = {2025},
  organization = {Google},
  url    = {https://developers.google.com/optimization/}
}
